\documentclass[11pt]{article}

\usepackage[a4paper,margin=1in]{geometry}
\usepackage{amsmath,amssymb}
\usepackage{mathtools}
\usepackage{booktabs}
\usepackage{graphicx}
\usepackage{enumitem}
\usepackage{microtype}
\usepackage{url}
\usepackage[colorlinks=true,linkcolor=blue,citecolor=blue,urlcolor=blue]{hyperref}

\newcommand{\dd}{\mathrm{d}}
\newcommand{\kb}{\kappa_{\rm b}}
\newcommand{\vv}{\mathbf{v}}
\newcommand{\vk}{\mathbf{k}}
\newcommand{\vr}{\mathbf{r}}

\title{\textbf{Flexural-wave drag on free-standing elastic sheets:\\
a universal power step at a tension-tuned Landau critical velocity}}
\author{Michael T. Tavis\thanks{Corresponding author: Michael T. Tavis,
m.tavis@sbcglobal.net}\\
\small Independent Researcher, Lomita, CA, USA
\and Richard Phillips\\
\small Independent Researcher, Georgetown, TX, USA}
\date{November 2026}

\begin{document}
\maketitle

\begin{abstract}
\noindent An object moving across a thin elastic sheet loses energy by radiating
bending ripples --- flexural waves --- in close analogy to the wave resistance felt by
a boat. For sheets under tension $\sigma$ the radiation switches on only above the
Landau critical velocity $v_c=\sqrt{\sigma/\rho}$, where $\rho$ is the mass per unit
area; for a tension-free sheet the threshold is exactly zero. We derive the exact
radiated power for the two basic couplings. A steady normal point force $F_0$ gives a
step function: zero below $v_c$ and the constant $P=F_0^2/4\sqrt{\rho\kb}$ above it,
independent of both speed and tension, where $\kb$ is the bending rigidity. A
curvature-coupled inclusion instead switches on smoothly, as $P\propto(v^2-v_c^2)^2$.
Emission fills a forward cone of half-angle $\cos\theta_c=v_c/v$; in the tension-free
limit, where the group velocity is twice the phase velocity, short-wavelength
precursors run ahead of the mover while the obliquely emitted waves trail it. All
results are verified against an independent time-domain computation. The dispersion is
mathematically identical to the Bogoliubov spectrum of a dilute Bose--Einstein
condensate, with tension playing the role of interactions: the sheet is a classical,
vortex-free twin of a quantum fluid. Sweeping a focused laser spot across a
silicon-nitride membrane --- extending a wake-imaging technique already demonstrated on
macroscopic plates --- would deliver a threshold-resolved, vortex-free, quantitatively
calibrated test of the Landau drag law with a continuously tunable critical velocity,
and the step height would measure $\sqrt{\rho\kb}$ from a single force.
\end{abstract}

\section{Introduction}
\label{sec:intro}

A boat moving across deep water feels, beyond viscous resistance, a \emph{wave drag}:
part of the work done against it is carried away by the surface waves it excites. The
same physics recurs wherever a localized disturbance moves through or along a medium
that supports waves, and its on/off switch is governed by a single kinematic rule,
formulated by Landau in the theory of superfluids \cite{Landau1941}: steady radiation is
possible only if the object's speed $v$ exceeds the minimum of the wave phase velocity,
\begin{equation}
v_c=\min_k\,\frac{\omega(k)}{k},
\label{eq:landau}
\end{equation}
where $\omega(k)$ is the \emph{dispersion relation} --- the frequency $\omega$ of a wave
as a function of its wavenumber $k$ (wavenumber $=2\pi/$wavelength). This threshold
$v_c$ is called the Landau critical velocity. Two classical examples are well studied.
On a liquid surface, capillary--gravity waves have a minimum phase speed
($\approx23$ cm/s for water), below which an object feels no wave resistance ---
the result of Rapha\"el and de~Gennes \cite{Raphael1996}, tested experimentally by
Burghelea and Steinberg \cite{Burghelea2001}, who found an onset whose precise
character (discontinuous or continuous) is still debated. On floating ice sheets,
flexural--gravity waves (bending waves of the ice stiffened by buoyancy) likewise have
a minimum phase speed, and the wave resistance of vehicles crossing ice is a mature
engineering subject \cite{Squire1996,Fryba1972}. The quantum side has its own
experimental history: ion-drift experiments in superfluid $^4$He at elevated pressure,
where vortex nucleation is suppressed, measured the Landau critical velocity for roton
creation directly \cite{Allum1977,Ellis1985}, and flowing polariton condensates show
the onset of radiative drag past obstacles near the Landau velocity \cite{Amo2009}.

This paper treats the remaining member of the classical family, the most extreme one: a
\emph{free-standing thin elastic sheet}, with no liquid, foundation, or gravity beneath
it. Such sheets are ordinary laboratory objects: suspended graphene membranes
\cite{Bunch2007}, silicon-nitride (SiN) drums \cite{Zwickl2008,Tsaturyan2017}, and
other two-dimensional materials. Their transverse ripples --- \emph{flexural waves},
the out-of-plane bending undulations of the sheet, as distinct from in-plane sound ---
obey the dispersion relation
\begin{equation}
\omega^2(k)=\frac{\sigma}{\rho}\,k^2+\frac{\kb}{\rho}\,k^4 ,
\label{eq:disp}
\end{equation}
where $\rho$ is the sheet's mass per unit area (kg/m$^2$), $\sigma$ its tension (the
in-plane stretching force per unit length, N/m), and $\kb$ its \emph{bending rigidity}
(the energy scale of curvature, in joules; $\kb\approx1.2$ eV for graphene
\cite{Fasolino2007,Lindahl2012}). Equation~\eqref{eq:landau} then gives
\begin{equation}
v_c=\sqrt{\sigma/\rho}:
\label{eq:vc}
\end{equation}
the critical velocity is set by the tension alone, and for a tension-free sheet it is
\emph{exactly zero}. Tension in such devices is set lithographically or tuned
electrostatically, so \eqref{eq:vc} is an experimental knob: one can slide the drag
threshold at will.

The \emph{wake} of a moving source on such a sheet has in fact just been imaged: Rus
\emph{et al.}\ \cite{Rus2024} swept a laser spot across a thin plate and photographed
the parabolic flexural wake, demonstrating its universal rescaling with source speed
--- the tension-free limit of the present geometry, realized with the very actuation
we analyze in Sec.~\ref{sec:exp}. What has not been computed, to our knowledge, is the
\emph{drag}: we find no prior calculation of the radiated power or drag force for a
load moving on an unsupported sheet, with or without tension. The classical
moving-load plate literature concerns the response or includes a foundation:
Fr\'yba's monograph \cite{Fryba1972}, whose plate chapter (Ch.~16) opens by noting
that the problem had ``received but scant attention'' and treats deflections only,
places its infinite-plate analysis (Ch.~17) on an elastic foundation --- the
finite-critical-velocity case of the ice-sheet family \cite{Squire1996}, not the
free sheet. That calculation is this paper's subject, and its results
are two exact laws. For a steady normal point force $F_0$ moving at speed $v$ (a
``pressing'' load), the radiated power is a step function,
\begin{equation}
P_{\rm load}=\frac{F_0^2}{4\sqrt{\rho\kb}}\;\theta(v-v_c),
\label{eq:step}
\end{equation}
independent of both $v$ and $\sigma$ above threshold --- the step slides with tension
but its height never changes. For a \emph{curvature-coupled inclusion} --- an adsorbed
particle or molecule that locally dimples the sheet, coupling to curvature with
strength $\Theta$ rather than pressing with a fixed force --- the onset is instead
smooth,
\begin{equation}
P_{\rm curv}=\frac{3\,\Theta^2}{32\,\rho\,a^5}\,\big(v^2-v_c^2\big)^2\,\theta(v-v_c),
\qquad a\equiv\sqrt{\kb/\rho}
\label{eq:curv}
\end{equation}
(the constant $a$, with units m$^2$/s, is a diffusivity-like parameter of the
dispersion, not a length). The corresponding drag forces are $F=P/v$: a $1/v$ law for
the load and, in the tension-free limit, a $v^3$ law for the inclusion --- opposite
velocity trends that identify the coupling experimentally. Emission is confined to a
forward cone, and the wake has both leading and trailing structure: short-wavelength
precursors outrun the source while obliquely emitted waves trail it
(Sec.~\ref{sec:laws}).

The dispersion \eqref{eq:disp} has an exact quantum twin: the Bogoliubov spectrum of a
dilute Bose--Einstein condensate, $\omega^2=c^2k^2+(\hbar k^2/2m)^2$, with tension
playing the role of interatomic interactions and bending rigidity that of the
single-particle kinetic energy. The membrane results therefore map onto
``Bogoliubov--\v{C}erenkov radiation'' from an obstacle in a flowing condensate
\cite{Carusotto2006}, including the upstream precursors; the correspondence, and what
the membrane adds to the quantum experiments, are developed in Sec.~\ref{sec:quantum}.

Who should care? Four audiences. In nanotribology, friction on suspended
two-dimensional materials differs measurably from the supported case
\cite{Lee2010,Vanossi2013}, with flexural phonons implicated qualitatively in
simulations \cite{Smolyanitsky2012}; Eqs.~\eqref{eq:step}--\eqref{eq:curv} supply the
analytic, parameter-free radiative channel with falsifiable signatures. In
nanomechanics, the step height measures the product $\sqrt{\rho\kb}$ directly from a
force --- a frequency-sweep-free metrology of bending rigidity. In wave physics,
the free sheet completes the capillary--gravity/ice-sheet family as its unique
zero-threshold member. And in quantum fluids, where stirring experiments observe
dissipation well below the Landau velocity because vortex nucleation intervenes
\cite{Raman1999,Desbuquois2012}, the vortex-free membrane offers a threshold-resolved,
quantitatively calibrated test of the Landau drag law with a tunable critical velocity
(Sec.~\ref{sec:quantum}). The deep root of the constant in \eqref{eq:step} is
classical: the driving-point mobility (velocity response per unit force) of an
infinite plate under a \emph{stationary oscillating} force is famously real and
frequency-independent, $Y=1/8\sqrt{\kb\rho}$ (Cremer, Heckl, and Petersson
\cite{CremerHeckl}, Ch.~4); Eq.~\eqref{eq:step} is the moving-source counterpart of
that fact, which to our knowledge has not been stated --- the moving source absorbs
exactly four times the stationary-source power $F_0^2Y/2$ --- and the threshold step,
cone, and inclusion law have no classical analogue.

Section~\ref{sec:model} defines the model, Sec.~\ref{sec:laws} derives the laws,
Sec.~\ref{sec:verify} describes the independent verification, Sec.~\ref{sec:exp}
analyzes measurability and proposes the experiment, and Sec.~\ref{sec:disc} states
limitations. Appendices give derivation and numerical details. The method originates in
a gravitational-analogue context in our earlier work \cite{TavisPhillips2026}; that
reference is an unrefereed preprint and is cited for provenance only --- the present
article is self-contained, with the complete derivation, including its normalization,
in Appendix A, and an independent numerical check in Appendix B.

\section{Model}
\label{sec:model}

The transverse displacement $h(\vr,t)$ of a thin sheet (the local out-of-plane
deflection at position $\vr=(x,y)$) obeys the standard thin-plate equation
\cite{LandauElasticity} driven by a moving source,
\begin{equation}
\rho\,\partial_t^2h=-\kb\nabla^4h+\sigma\nabla^2h+S(\vr-\vv t),
\label{eq:eom}
\end{equation}
whose free waves obey \eqref{eq:disp}. We consider two source types. A \emph{normal
point load}, $S=F_0\,\delta^2(\vr-\vv t)$, models anything that presses on the sheet
with a steady force while moving: a dragged tip in contact, a gravity-loaded slider,
or --- as developed in Sec.~\ref{sec:exp} --- the radiation pressure of a focused
laser spot. A \emph{curvature-coupled inclusion},
$S=\Theta\,\nabla^2\delta^2(\vr-\vv t)$, models an adsorbed object with no net normal
force that locally prefers (or imprints) curvature --- the leading coupling of a
force-free adsorbate, and also (Sec.~\ref{sec:exp}) the form taken by a photothermal
bending moment. The coupling strength $\Theta$ has units of energy$\times$length
(J$\cdot$m); on a tensioned sheet the static inclusion imprints a dimple of volume
$\Theta/\sigma$, which gives $\Theta$ its physical reading.

In Fourier space each wave mode $h_\vk$ is an independent harmonic oscillator of
frequency $\omega_k$ and modal inertia $\rho$, driven at the \emph{trace frequency}
$\omega_d=\vk\cdot\vv$ --- the rate at which the moving source's phase sweeps past a
wave of wavevector $\vk$. Steady radiation occurs where the drive is resonant,
$\omega_k=\vk\cdot\vv$, which has solutions precisely when $v>v_c$ --- Landau's
criterion \eqref{eq:landau} in this geometry.

\section{The two drag laws}
\label{sec:laws}

\begin{figure}[t]
\centering
\includegraphics[width=\textwidth]{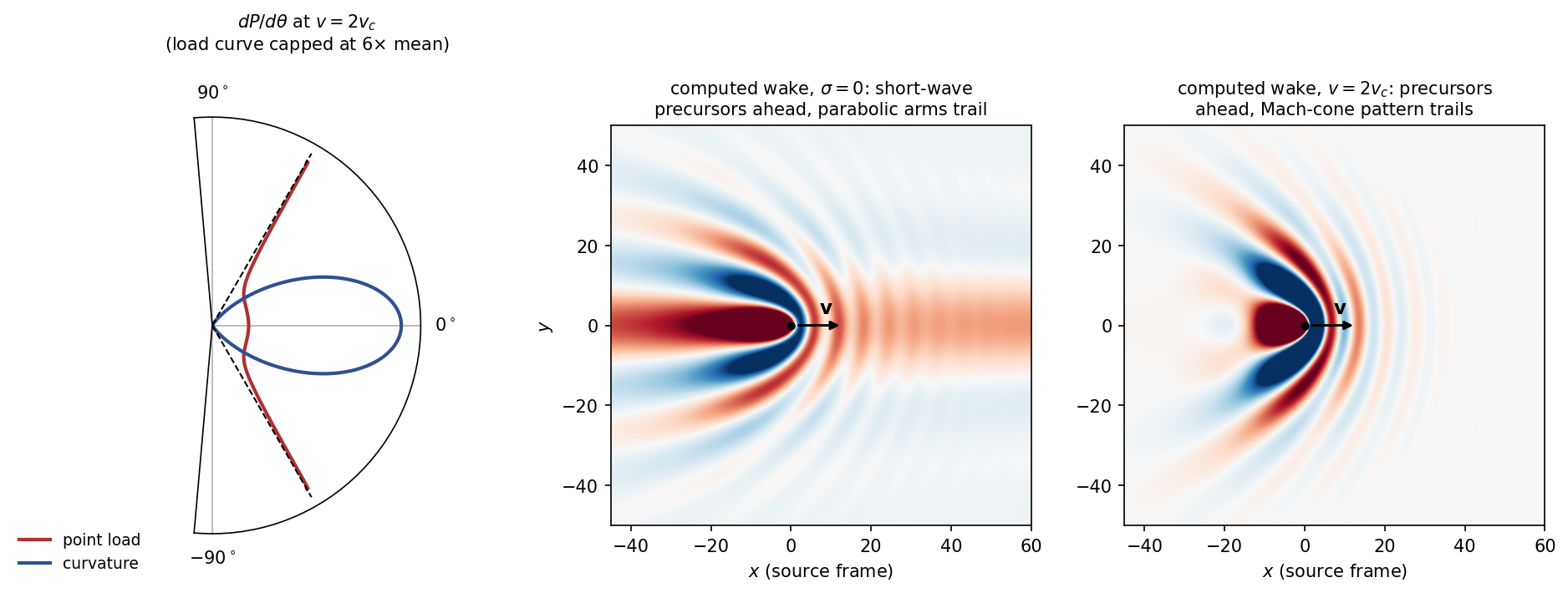}
\caption{Emission geometry and computed wakes. Left: angular distribution of the
radiated power $dP/d\theta$ at $v=2v_c$ ($\theta$ measured from the direction of
motion). No power is emitted outside the cone $|\theta|<\theta_c=\arccos(v_c/v)$
(dashed); inside it, the point load (red) radiates most strongly toward the cone edges
(an integrable peak, capped at $6\times$ the mean for display), while the curvature
inclusion (blue) radiates mostly forward. Middle: steady-state displacement field
$h(x,y)$ of a tension-free sheet in the frame of the source (moving along $+x$ at
speed $v$; computed from Eq.~\eqref{eq:eom} with weak damping; the non-radiating
co-moving dimple is filtered out for clarity). Short-wavelength precursors run ahead;
the parabolic arms ($|\theta|>45^\circ$ emission) trail. Right: the same at $v=2v_c$
on a tensioned sheet: precursors ahead, Mach-like fronts from the slow cone-edge modes
trailing.}
\label{fig:wake}
\end{figure}

The time-averaged power radiated by the moving source is (derived, including the
normalization, in Appendix~A; checked independently in Appendix B)
\begin{equation}
P=\int\!\frac{\dd^2k}{(2\pi)^2}\;\frac{\pi\,|S_\vk|^2}{\rho}\;
\delta\!\big(\omega_k-\vk\cdot\vv\big),
\label{eq:master}
\end{equation}
with $S_\vk=F_0$ for the load and $S_\vk=\Theta k^2$ for the inclusion. The resonance
selects, for each emission angle $\theta$ (measured from $\vv$), the single wavenumber
\begin{equation}
k^*(\theta)=\frac{\sqrt{v^2\cos^2\theta-v_c^2}}{a},
\qquad\text{existing for }\cos\theta>\frac{v_c}{v}:
\label{eq:kstar}
\end{equation}
emission fills a \emph{forward cone} of half-angle $\theta_c=\arccos(v_c/v)$
(Fig.~\ref{fig:wake}, left) --- the membrane analogue of the Cherenkov/Mach cone.

The geometry of the resulting wake is subtle, because for quadratic dispersion the
group velocity (the speed at which wave energy travels) exceeds the phase velocity. In
the tension-free limit $v_g=2v_{\rm ph}$ exactly; with tension the ratio runs from 1
at $k\to0$ (the cone edge, where modes travel at $v_c$) to 2 at large $k$. A packet
emitted at angle $\theta$ in the tension-free case moves, in the frame of the source,
with velocity $v_g\cos\theta-v=v\cos2\theta$ along the direction of motion: the
small-angle, short-wavelength emission ($|\theta|<45^\circ$) \emph{outruns} the source
--- precursor wavefronts ahead of the mover, opposite to a boat's --- while the
oblique emission ($|\theta|>45^\circ$) trails it. The constant-phase curves are
confocal parabolas \cite{Rus2024}. With tension the cone-edge modes, which carry much
of the point-load power (Fig.~\ref{fig:wake}, left), travel at only $v_c<v$ and
necessarily trail, producing Mach-like trailing fronts in addition to the precursors
--- the same two-sided pattern known from Bogoliubov--\v{C}erenkov radiation in
condensates \cite{Carusotto2006}. Both regimes are shown as computed wakes in
Fig.~\ref{fig:wake}.

\begin{figure}[t]
\centering
\includegraphics[width=\textwidth]{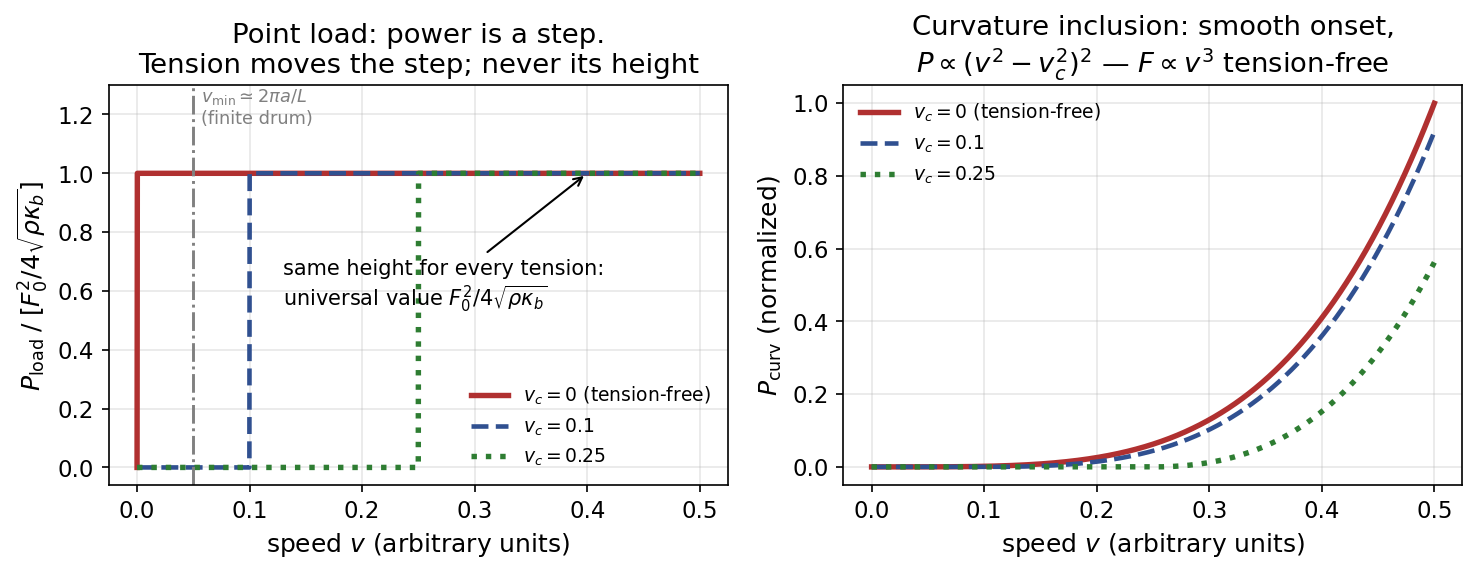}
\caption{The two exact drag laws. Left: for a normal point load the radiated power is a
universal step --- zero below $v_c=\sqrt{\sigma/\rho}$, and the constant
$F_0^2/4\sqrt{\rho\kb}$ above it, independent of speed and tension; tuning the tension
slides the step without changing its height. (On a finite drum of size $L$, radiation
additionally requires $v>v_{\min}\simeq2\pi a/L$, dash-dotted marker; see
Sec.~\ref{sec:exp}.) Right: a
curvature-coupled inclusion switches on smoothly as $(v^2-v_c^2)^2$. Drag forces
follow as $F=P/v$: a $1/v$ law versus (tension-free) a $v^3$ law --- opposite velocity
trends that identify the coupling.}
\label{fig:laws}
\end{figure}

Carrying out \eqref{eq:master} over the cone (Appendix A: the angular integral
collapses under the substitution $s=v\sin\theta$) gives Eqs.~\eqref{eq:step} and
\eqref{eq:curv} exactly. The striking feature of the point-load result ---
$P$ independent of $v$ \emph{and} of $\sigma$ above threshold --- arises from an exact
cancellation: as the cone narrows (less solid angle), the resonant wavenumber grows
(more modes per angle), and for the flexural dispersion the two effects cancel
identically. Figure~\ref{fig:laws} displays both laws.

Below threshold the sheet carries only a co-moving, non-radiating deformation and the
steady drag vanishes --- on an infinite sheet. On a finite drum of size $L$ the wave
spectrum is discrete, and two finite-size features appear: radiation requires the
resonant wavelength to fit, $v>v_{\min}\simeq2\pi a/L$ even at zero tension
(quantified in Sec.~\ref{sec:exp}), and below that cutoff the drag is not zero but a
comb of narrow resonances --- drag peaks of fractional width $\sim1/Q$ at each speed
where the trace frequency $\vk\cdot\vv$ matches a discrete drum mode --- whose
detailed spectroscopy we leave to future work.

\section{Independent verification}
\label{sec:verify}

Resonant-shell formulas like \eqref{eq:master} are notoriously easy to get wrong by
factors of two (our own first pass at the three-dimensional analogue was corrected this
way \cite{TavisPhillips2026}). We therefore verified both laws against a computation
that uses no response-function formalism at all: each Fourier oscillator is driven from
rest by the moving source, its exact closed-form energy is evaluated at time $T$, the
total is summed over a fine $(k,\theta)$ grid, and the secular rate $E(T)/T$ is
extrapolated. The comparison (Appendix B, Table~\ref{tab:verify}) agrees with
\eqref{eq:step} and \eqref{eq:curv} to 0.4--3\% with the expected $1/T$ transient
convergence, confirms the universal step height in the presence of tension, and
confirms that below threshold $E(T)/T$ decays toward zero (no steady radiation).

\section{Measurability and proposed experiment}
\label{sec:exp}

\subsection{Competing dissipation}
\label{sec:damp}

\begin{figure}[t]
\centering
\includegraphics[width=0.78\textwidth]{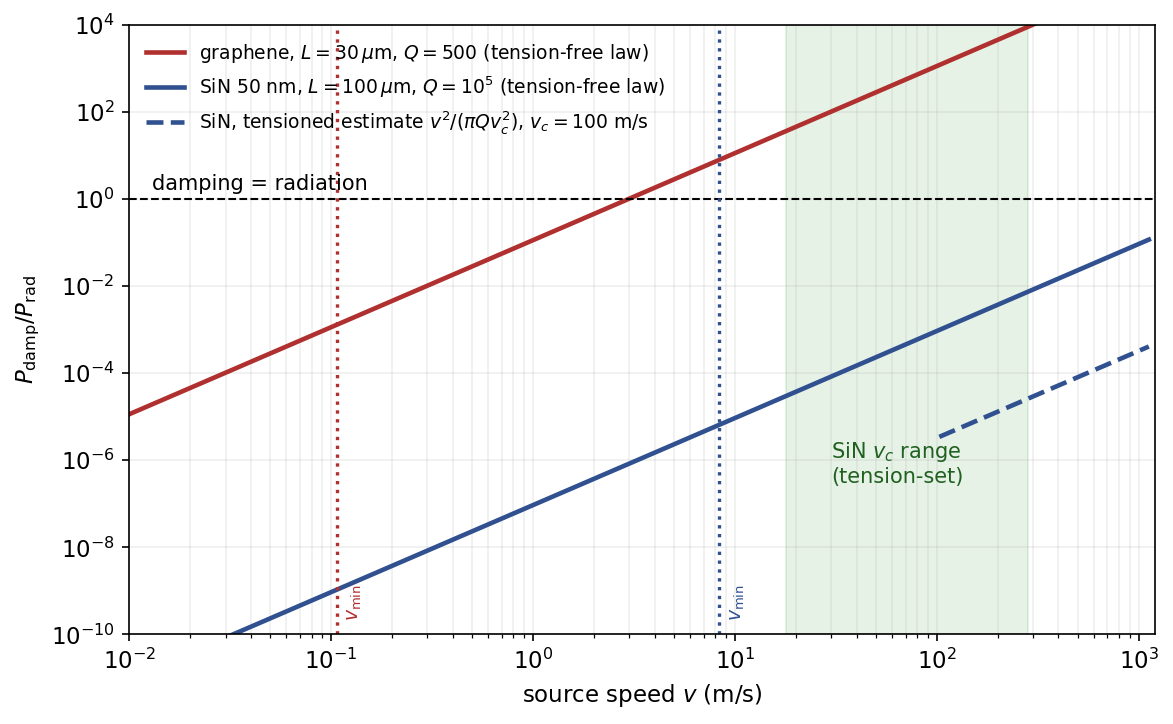}
\caption{Measurability map: damping-to-radiation ratio versus source speed. Solid:
the tension-free estimate \eqref{eq:ratio} for the two platforms. Dashed: the
tension-dominated estimate \eqref{eq:ratioT} for stressed SiN (representative
$v_c=100$ m/s), valid in the shaded tension-set window where the solid SiN curve is
not. Dotted verticals: finite-size cutoffs $v_{\min}=2\pi a/L$. Radiation dominates
below the horizontal dashed line.}
\label{fig:window}
\end{figure}

Real membranes have intrinsic losses, characterized by the quality factor $Q$ (the
number of radians of oscillation before the stored energy decays by $e$). The moving
load works against this channel too, through its co-moving deformation. Two regimes
must be distinguished, because the estimate depends on which term of \eqref{eq:disp}
dominates at the wavelengths that store the deformation energy. For a tension-free
sheet the quasistatic dissipation integral is dominated by its long-wavelength
(infrared) end; cutting it at the drum size (Appendix A) gives
\begin{equation}
\frac{P_{\rm damp}}{P_{\rm rad}}\;\simeq\;\frac{v^2L^2}{2\pi^3\,Q\,a^2}
\qquad(\text{tension-free}).
\label{eq:ratio}
\end{equation}
For a tension-dominated sheet (stressed SiN in its operating window) the same integral
is instead dominated by its short-wavelength end, cut at the tension-to-bending
crossover $k\simeq v_c/a$ (Appendix A), giving
\begin{equation}
\frac{P_{\rm damp}}{P_{\rm rad}}\;\simeq\;\frac{v^2}{\pi\,Q\,v_c^2}
\qquad(\text{tension-dominated}).
\label{eq:ratioT}
\end{equation}
Both are order-of-magnitude estimates; both are plotted in Fig.~\ref{fig:window}. In
either form, radiation dominates by orders of magnitude throughout the proposed SiN
window --- using for $Q$ not the headline figures of soft-clamped low-order modes
($10^8$) but the mode- and frequency-appropriate $Q\sim10^4$--$10^5$ of a 50-nm film
at the $\sim$10 MHz wake frequencies, since dissipation dilution weakens at high $k$
\cite{Tsaturyan2017,Chakram2014}. Even where the channels compete they separate
cleanly on a velocity sweep, since $F_{\rm damp}\propto v$ while
$F_{\rm rad}\propto1/v$. (The spot-size form factor of Sec.~\ref{sec:optical}
suppresses $P_{\rm rad}$ and so raises these ratios, by at most a factor
$\sim$2 at the top of the SiN window --- invisible on the logarithmic scale of
Fig.~\ref{fig:window}.) Other channels require one sentence each: gas damping demands
high vacuum (at ambient pressure squeeze-film and acoustic loading swamp everything
and also invalidate the vacuum dispersion \eqref{eq:disp}); acoustic radiation into
the clamping frame (phonon tunneling) is relevant at MHz frequencies and also absorbs
the boundary echo; thermoelastic damping grows at high $k$; and heating by the drive
laser shifts $\sigma$ --- hence $v_c$ --- during the sweep, a self-interaction
quantified in Sec.~\ref{sec:optical}.

\subsection{Why contact probes cannot reach threshold}

The obvious experiment --- friction-force microscopy, dragging an AFM (atomic force
microscope) tip across a suspended sheet --- cannot reach the radiative regime: tips
scan at $\mu$m/s to mm/s, two to four orders of magnitude below the finite-size cutoff
($v_{\min}\approx0.1$ m/s for a 30-$\mu$m graphene drum, $\approx$8 m/s for a
100-$\mu$m SiN membrane). Contact-probe measurements are therefore limited to the
sub-threshold mode-comb regime, and we do not propose them as the primary test.

\subsection{The optical moving load}
\label{sec:optical}

A focused laser spot moving across the membrane is the natural realization of the
moving source, and the technique is proven: Rus \emph{et al.}\ \cite{Rus2024} swept a
laser spot across a macroscopic plate and imaged the parabolic flexural wake directly,
and laser ultrasonics has long used moving continuous-wave spots to selectively
generate plate waves \cite{Li2018}.
The extension proposed here is to tensioned nanomembranes, where the threshold
appears, and from wake \emph{morphology} to calibrated wake \emph{power}. Honest
numbers for that extension follow.

\textbf{Platform.} Stoichiometric or low-stress SiN, thickness $t=50$ nm
($\kb=Et^3/12(1-\nu^2)\approx2.8\times10^{-12}$ J with $E=250$ GPa,
$\rho\approx1.55\times10^{-4}$ kg/m$^2$, $a\approx1.3\times10^{-4}$ m$^2$/s), drum
size $L\sim100\,\mu$m. Fabrication film stress of 1--250 MPa gives
$\sigma=\sigma_{3\rm D}t=0.05$--$12.5$ N/m and $v_c=18$--$284$ m/s; high-stress
stoichiometric nitride ($\sim$1 GPa) extends this to $v_c\approx570$ m/s. Radiated
wavelengths $\lambda^*=2\pi a/v\approx3$--$80\,\mu$m across the 10--300 m/s window
(8.4 $\mu$m at 100 m/s, 2.8 $\mu$m at 300 m/s) are imaging-friendly.

\textbf{Force.} The radiation-pressure force on a partially transmissive membrane of
reflectance $R$ and absorptance $A$ is $F_0=(2R+A)\,P_{\rm opt}/c\approx2R\,P_{\rm
opt}/c$ (the transmitted light carries its momentum through); for bare 50-nm SiN
($n\approx2$, $R\approx0.08$--$0.33$ from 1550 to 532 nm, $A\lesssim10^{-4}$ in the
near infrared) this is 0.5--2 pN per milliwatt --- not the perfect-reflector
6.7 pN/mW. A metallized or
photonic-crystal-patterned membrane approaches $R\approx1$ at the cost of added mass
and optical absorption; we take bare SiN with $F_0\sim10$ pN at 10 mW as the
conservative design point.

\textbf{What the light actually pushes on --- and which law it tests.} Radiation
pressure is a true normal point load. Absorbed light is not: on a \emph{flat},
symmetric membrane, local heating produces an in-plane thermal stress (a local tension
perturbation), which to linear order exerts \emph{no} transverse force; it couples
only through pre-existing deflection. With through-thickness asymmetry --- a coating,
or asymmetric absorption --- heating produces a thermal bending moment $M$, entering
the plate equation as $\nabla^2M$: precisely the \emph{curvature-type} source
$\Theta_{\rm eff}\nabla^2\delta^2$, not the point load \cite{Metzger2004}. Its
effective size is the thermal spot (diffusion length
$\ell_{\rm th}=\sqrt{D_{\rm th}\tau}$, comparable to $\lambda^*$ at MHz trace
frequencies for SiN), with order-unity thermal phase lags. The experimental
consequence is sharp, and we state it as a feature rather than a defect: \emph{the
coating selects the coupling}. A high-reflectance membrane driven by radiation
pressure tests the step law \eqref{eq:step}; an absorbing membrane driven
photothermally tests the smooth law \eqref{eq:curv}. One platform can realize both
laws, and the velocity exponent of the measured drag identifies which source dominates
--- but any quantitative test requires the device-specific decomposition of the
optical drive into $F_0$ and $\Theta_{\rm eff}$, with the radiation-pressure value a
floor only for the point-load-symmetric part of the response. The magnitude of the
photothermal channel is not small: the thermal bending moment of a plate is
$M\simeq\chi\,E\alpha_{\rm th}\Delta T\,t^2/6(1-\nu)$, where $\chi\in[0,1]$ measures
the through-thickness absorption asymmetry ($\chi\approx0$ for a bare symmetric
membrane, order unity for a coated one), and integrating it over the thermal spot
gives $\Theta_{\rm eff}=\!\int\!M\,\dd^2r\sim\chi\times4\times10^{-20}$ J\,m per
$\mu$W absorbed (SiN values, $\ell_{\rm th}\sim3\,\mu$m). Inserted in
\eqref{eq:curv}, even microwatt-level asymmetrically absorbed power then drives a
curvature-channel radiated power that can exceed the radiation-pressure channel by
orders of magnitude --- consistent with photothermal excitation being the operative
mechanism in the plate experiment of Ref.~\cite{Rus2024}, and the quantitative reason
the coating choice, not the laser power, decides which law is measured. The
quantitative consequence for a \emph{bare} membrane deserves emphasis: at the 10-mW
design point with absorptance $\sim10^{-4}$ (1 $\mu$W absorbed), an asymmetry as
small as $\chi\sim10^{-3}$--$10^{-2}$ (the range reflecting the thermal-spot form
factor) already makes the curvature channel comparable to the radiation-pressure
step channel. On bare SiN, therefore, the robust observables are the
\emph{threshold} and the \emph{smooth law}; a clean measurement of the step law
requires a metallized or photonic-crystal membrane, where radiation pressure is
enhanced by $1/R$-fold and the absorbed power is characterized and controlled. Heating also
shifts the tension: with membrane-limited conduction, $\Delta T\approx
P_{\rm abs}\ln(L/w)/(2\pi\kappa_{\rm th}t)\approx5$ K per $\mu$W absorbed (SiN,
$\kappa_{\rm th}\approx3$ W/m\,K), i.e.\ $\Delta\sigma=Et\alpha_{\rm th}\Delta T/
(1-\nu)\approx0.1$--$0.2$ N/m per $\mu$W (taking
$\alpha_{\rm th}\approx1.5$--$2.5\times10^{-6}$ K$^{-1}$ for LPCVD SiN) --- negligible for high-stress devices at
near-infrared wavelengths where SiN absorption is $\lesssim10^{-4}$, but for
low-stress devices ($\sigma\sim0.05$ N/m) a shift this size would overwhelm the
threshold being measured, so signature (i) requires either high stress or strict
absorbed-power control.

\textbf{Spot size.} The point-load laws acquire a form factor for a Gaussian spot of
radius $w$: $|S_k|^2\to F_0^2e^{-k^{*2}w^2/2}$, so universality of the step requires
$\lambda^*\gg2\pi w$. With $w=0.5\,\mu$m the on-axis suppression factor is 0.95 at
$v=100$ m/s ($v_c=50$ m/s) but 0.53 at $v=300$ m/s ($\lambda^*=2.8\,\mu$m; the
cone-integrated suppression is milder, $\approx0.75$, since oblique emission has
smaller $k^*$): the step is flat over most, not all, of the window, and the predicted
form-factor roll-off is itself a checkable curve.

\textbf{Scanning.} Sweeping 10--300 m/s over 100 $\mu$m is beyond ordinary
galvanometers; a resonant scanner reaches it with sinusoidal (few-percent-constant
only near center) velocity, and the better tool is an acousto-optic deflector with a
chirped drive, accepting its known astigmatic defocus at high sweep rates. Crossing
time is $L/v=0.3$--$10\,\mu$s, and the echo-free window (before boundary reflections
return) is $t\lesssim L/2v=0.17$--$5\,\mu$s across the window.

\textbf{Signal and noise.} For $F_0=10$ pN at $v=100$ m/s ($v_c=50$ m/s), the
radiated power is $P\approx1.2\times10^{-15}$ W at a wake frequency near 10 MHz, which
spreads into a displacement amplitude of only $h\sim0.5$--1 pm at 10--30 $\mu$m from
the source --- \emph{below} both the room-temperature Brownian motion of a drum mode
near 10 MHz ($\approx1.6$ pm per mode) and the single-shot noise of a
fm$/\sqrt{\rm Hz}$-class interferometer gated at microseconds (3--5 pm). The rescue is
that the wake is deterministic and phase-locked to the sweep trigger while the thermal
bath is not: coherent averaging over $N$ repeated sweeps gains $\sqrt{N}$, so
$N\sim10^3$--$10^4$ sweeps --- seconds of data at kHz sweep rates --- brings the wake
an order of magnitude above both floors. The detection is thus ns-gated stroboscopic
interferometry or a scanned fast single-point probe \cite{Barg2017} over repeated
triggered sweeps, not single-shot full-field imaging; and the averaging budget is
\emph{per probe position}, so a full $100\times100$-point wake map takes hours at kHz
sweep rates --- long but routine for stroboscopic scanning --- while a single line cut
across the cone, sufficient for signatures (i) and (ii) below, takes minutes.

\textbf{Proposed experiment.} Sweep the spot across a stressed SiN membrane at
$v=10$--$300$ m/s and reconstruct the flexural wake stroboscopically within the
echo-free window, averaging phase-locked over $10^3$--$10^4$ sweeps. Three
signatures, in increasing order of stringency: (i) the \emph{onset} of a wake at
$v=v_c$, sliding with electrostatically tuned tension exactly as $\sqrt{\sigma/\rho}$;
(ii) the \emph{cone angle} $\cos\theta_c=v_c/v$, with precursor fronts ahead and
Mach-like fronts behind (Fig.~\ref{fig:wake}); (iii) the \emph{universal step}: the
radiated energy per sweep --- what is actually measured is not a steady power at the
$\sim$10 MHz wake frequency but the integrated transient wake energy within the
echo-free window, accumulated phase-locked over the repeated sweeps and converted to
a power through the known sweep kinematics --- equal to
$F_0^2/4\sqrt{\rho\kb}$ per unit time above threshold, independent of $v$ and
$\sigma$; which, inverted, measures the membrane's $\sqrt{\rho\kb}$ from a single
calibrated force without any frequency sweep. Per the preceding paragraphs,
signature (iii) requires the high-reflectance membrane; signatures (i) and (ii) are
robust on a bare one.

\textbf{Graphene, demoted to the sub-threshold role.} We originally envisioned
suspended graphene as the strong-coupling platform, since at face value a 1-pN load at
1 m/s suffers radiative drag of 0.64 pN. That scenario does not survive scrutiny, and
we flag it as an idealized illustration only: as-fabricated graphene drums carry
native tension of 0.03--1 N/m \cite{Bunch2007}, i.e.\ $v_c\approx200$--1000 m/s, and
reaching the tension-free regime at 1 m/s would require cancelling that tension to a
part in $10^5$--$10^6$ on a flat drum, which no demonstrated technique achieves.
Moreover a piconewton point load deflects an atomically thin sheet far beyond its
thickness at the relevant wavelengths (geometric nonlinearity: the sheet dynamically
generates the very tension assumed absent), thermal fluctuations renormalize $\kb$
upward at micron scales \cite{Fasolino2007}, and a monolayer reflects so little light
that optical forces are $\sim$0.08 pN/mW. Graphene's realistic role is the
\emph{sub-threshold} one: mode-comb spectroscopy by slow contact probes, where its
low $v_{\min}$ and strong coupling are assets.

\section{Mapping to Bogoliubov--\v{C}erenkov radiation in condensates}
\label{sec:quantum}

The correspondence noted in the Introduction is exact at the level of the spectrum:
Eq.~\eqref{eq:disp} \emph{is} the Bogoliubov dispersion of a dilute two-dimensional
Bose--Einstein condensate under the dictionary
$\sigma/\rho\leftrightarrow c^2$ (interaction-set sound speed, tunable by a Feshbach
resonance as tension is tunable by a gate voltage) and
$\sqrt{\kb/\rho}\leftrightarrow\hbar/2m$. Three consequences follow.

First, the tension-free sheet is the classical mirror of the \emph{ideal} Bose gas,
whose quadratic dispersion gives zero Landau critical velocity --- the textbook reason a
non-interacting condensate is not a superfluid. Our step law \eqref{eq:step} is the
classical drag law of that regime.

Second, the two-sided wake of Sec.~\ref{sec:laws} has already been seen --- in the
quantum system. Carusotto \emph{et al.}\ \cite{Carusotto2006} showed that a defect in
a supersonically flowing condensate emits Bogoliubov--\v{C}erenkov radiation whose
particle-like (quadratic) branch produces a fan of \emph{upstream} precursors and
whose phonon-like branch produces trailing Mach fronts, reproducing density-modulation
profiles observed in condensate-flow experiments (see \cite{Carusotto2006} and
references therein). The membrane wake of Fig.~\ref{fig:wake} is the classical twin,
for the identical kinematic reason.

Third --- and this is what the membrane adds --- no system has yet delivered a
\emph{threshold-resolved, vortex-free, quantitatively calibrated} measurement of the
Landau drag law with a tunable critical velocity. The closest approaches each miss a
piece. Ion-drift experiments in pressurized superfluid $^4$He
\cite{Allum1977,Ellis1985} are genuinely vortex-free and measured the Landau velocity
for roton creation with precision --- but the threshold is fixed by the helium
dispersion rather than tunable, the drive is an electric field with the drift velocity
inferred from field-dependent mobility rather than a steady calibrated force, and the
supercritical dissipation is tested through $v(E)$ curves rather than as an absolute
radiated power. Atomic-gas stirring experiments in three \cite{Raman1999} and two
\cite{Desbuquois2012} dimensions observe dissipation onsets at roughly a quarter to a
half of the Landau velocity because vortex nucleation --- a channel tied to the
quantized circulation of the quantum fluid --- preempts wave radiation, and the
dissipated power is inferred from heating. Polariton condensates flowing past defects
\cite{Amo2009} show Bogoliubov--\v{C}erenkov drag onsets near the Landau velocity, but
in a driven-dissipative fluid where loss and vortex channels again compete. The
capillary--gravity measurement \cite{Burghelea2001} is classical and vortex-free, but
the onset character remains disputed and is complicated by finite object size, and
the supercritical law is not parameter-free. A classical membrane has no quantized
vortices, its threshold is a fabrication/gate knob, its supercritical law
\eqref{eq:step} is exact and parameter-free, and the proposed measurement infers the
radiated power from an imaged wake through an independently verified dispersion ---
not a direct force readout, but a calibrated one. Within those stated terms, the
experiment of Sec.~\ref{sec:exp} would be the cleanest test of the Landau drag law
yet performed, classical or quantum.

Open problems the correspondence poses: whether the universal step survives in the
condensate (the obstacle couples to density with Bogoliubov coherence factors absent
from the membrane vertex --- a well-posed calculation we have not done); and, in the
ground-state-cooled optomechanical regime, phonon-counting statistics of the wake ---
a single sentence of speculation we leave as such.

\section{Limitations and outlook}
\label{sec:disc}

Our treatment is linear, isotropic, and conservative: large loads
($F_0\gtrsim4v\sqrt{\rho\kb}$, and for atomically thin sheets any load deflecting the
sheet beyond its thickness) enter a nonlinear regime we do not treat; membranes
immersed in liquid are overdamped by hydrodynamic loading (the Zilman--Granek regime
\cite{ZilmanGranek1996}) and excluded --- the results apply to sheets in vacuum;
the photothermal channel is analyzed only to the level of identifying its source type
(curvature, not point load) and magnitude scales, and a device-specific model remains
to be built; and the damping comparisons
\eqref{eq:ratio}--\eqref{eq:ratioT} are order-of-magnitude estimates. Natural
extensions include the mass-defect channel (a moving inertial inhomogeneity, a
second-order response with a steeper velocity law), the sub-threshold mode-comb
spectroscopy accessible to slow contact probes, and quantum and thermal corrections at
millikelvin temperatures. The classical analogue of our step --- the real, constant
driving-point mobility of an infinite plate \cite{CremerHeckl} --- suggests the result
may also find use in macroscopic structural acoustics, wherever a load moves across an
unsupported panel.

\section*{Acknowledgments}

We thank Romain Fleury for helpful correspondence on the practical
discrimination of the two drag laws.
The derivations were developed and cross-checked, and the numerical computations and
manuscript preparation carried out, with the assistance of an AI system (Claude,
Anthropic); all results were verified and are the responsibility of the authors.

\section*{Data availability}

Python scripts reproducing every numerical result in this article (the shell-integral
evaluations, the time-domain verification, the computed wake fields, and all figures)
are archived with the preprint of this article.

\appendix

\section{Derivation of the drag laws}
\label{app:deriv}

Write $h(\vr,t)=\int\!\frac{\dd^2k}{(2\pi)^2}h_\vk(t)e^{i\vk\cdot\vr}$ with
$h_{-\vk}=h_\vk^*$. Equation~\eqref{eq:eom} makes each mode a driven oscillator,
$\rho\ddot h_\vk+\rho\,\omega_k^2h_\vk=S_\vk e^{-i\omega_dt}$, $\omega_d=\vk\cdot\vv$.
The normalization of \eqref{eq:master} follows from the secular growth of a resonantly
driven oscillator: the driven-from-rest solution (Appendix B) has, near resonance
$\Delta\equiv\omega_k-\omega_d\to0$, the long-time energy
\[
E_\vk(T)=\frac{|S_\vk|^2}{\rho}\,
\frac{\sin^2(\Delta T/2)}{\Delta^2}
+(\text{non-secular}),
\qquad
\frac{\sin^2(\Delta T/2)}{\Delta^2}\;\xrightarrow{T\to\infty}\;
\frac{\pi T}{2}\,\delta(\Delta),
\]
so each mode absorbs at the rate $\dot E_\vk=(\pi|S_\vk|^2/2\rho)\,
\delta(\omega_k-\omega_d)$, together with the mirror term
$(\pi|S_\vk|^2/2\rho)\,\delta(\omega_k+\omega_d)$, which fires on the opposite
half-plane $\omega_d<0$. Under the measure $\int\!\dd^2k/(2\pi)^2$ the substitution
$\vk\to-\vk$ (with $|S_{-\vk}|=|S_\vk|$) folds the mirror term onto
$\delta(\omega_k-\omega_d)$, doubling it: the net rate is Eq.~\eqref{eq:master}. (This normalization was additionally confirmed by the
independent time-domain sum of Appendix B --- a pure cross-check, not a calibration
--- and reproduces, in the stationary-source limit, the classical plate result: an
oscillating fixed force absorbs $F_0^2Y/2=F_0^2/16\sqrt{\rho\kb}$ through the
driving-point mobility $Y=1/8\sqrt{\kb\rho}$ \cite{CremerHeckl}, and the moving-source
step \eqref{eq:step} is exactly four times that.)

With $\omega_k=k\sqrt{v_c^2+a^2k^2}$ (recall $a=\sqrt{\kb/\rho}$, units m$^2$/s) the
resonance $\omega_k=kv\cos\theta$ has the single root \eqref{eq:kstar} and Jacobian
$\big|\partial_k(\omega_k-kv\cos\theta)\big|_{k^*}=a^2k^{*2}/(v\cos\theta)$. Then
\begin{equation}
P_{\rm load}
=\frac{F_0^2}{4\pi\rho}\!\int_{-\theta_c}^{\theta_c}\!\!
\frac{v\cos\theta\,\dd\theta}{a\sqrt{v^2\cos^2\theta-v_c^2}}
\;\overset{s=v\sin\theta}{=}\;
\frac{F_0^2}{4\pi\rho a}\!\int_{-R}^{R}\!\frac{\dd s}{\sqrt{R^2-s^2}}
=\frac{F_0^2}{4\rho a},
\end{equation}
with $R=\sqrt{v^2-v_c^2}$ --- all $v$ and $v_c$ dependence vanishing --- and
\begin{equation}
P_{\rm curv}=\frac{\Theta^2}{4\pi\rho a^5}\!\int_{-R}^{R}\!(R^2-s^2)^{3/2}\dd s
=\frac{3\,\Theta^2}{32\,\rho a^5}\,R^4 .
\end{equation}

For the damping estimates of Sec.~\ref{sec:damp}, the quasistatic co-moving
deformation $h_\vk=S_\vk/\rho\omega_k^2$ dissipates
$P_{\rm damp}=\int\!\frac{\dd^2k}{(2\pi)^2}\gamma_k\rho|\dot h_\vk|^2$ with
$\gamma_k=\omega_k/Q$ and $\dot h_\vk=-i(\vk\cdot\vv)h_\vk$. Tension-free
($\omega_k=ak^2$): the integral is infrared-dominated and cut at $k_{\min}=\pi/L$,
giving $P_{\rm damp}\simeq F_0^2v^2L^2/(8\pi^3\rho Qa^3)$ and the ratio
\eqref{eq:ratio}. Tension-dominated ($\omega_k=v_ck$): the integrand grows toward
large $k$ and is cut at the tension-to-bending crossover $k_{\max}=v_c/a$, giving
$P_{\rm damp}\simeq F_0^2v^2/(4\pi\rho Qav_c^2)$ and the ratio \eqref{eq:ratioT}.

\section{Time-domain verification}

Each driven-from-rest oscillator has the closed-form solution
$h_\vk(t)=C(e^{-i\omega_dt}-\cos\omega_kt)+ (i\omega_dC/\omega_k)\sin\omega_kt$ with
$C=-S_\vk/[\rho(\omega_k^2-\omega_d^2)]$; its energy at time $T$ is summed over a
$(k,\theta)$ grid (2500$\times$600, convergence checked by doubling). A Gaussian
source form factor $e^{-k^2R_s^2/2}$ of width $R_s=1$ (in units $\rho=a=1$) is
included in both the computation and the shell-integral prediction. Ratios of
$E(T)/T$ to the prediction:

\begin{table}[h]
\centering
\begin{tabular}{l c c c c c}
\toprule
Case & $v$ & $v_c$ & $T{=}4000$ & $T{=}8000$ & $T{=}16000$ \\
\midrule
load, tension-free & 0.2 & 0 & 0.991 & 0.996 & --- \\
load, tensioned & 0.2 & 0.1 & 0.992 & 0.998 & --- \\
curvature, tension-free & 0.2 & 0 & 1.122 & 1.061 & 1.030 \\
curvature, tensioned & 0.3 & 0.1 & 1.040 & 1.020 & --- \\
\bottomrule
\end{tabular}
\caption{Verification (units $\rho=a=1$): independent time-domain rate over analytic
prediction, converging as $1+\mathcal O(1/T)$ (deviations halve as $T$ doubles). Below
threshold ($v=0.09$, $v_c=0.1$, load) the rate decays --- $0.066,\,0.052,\,0.037$ at
$T=3000,6000,12000$ --- confirming the absence of steady radiation.}
\label{tab:verify}
\end{table}

\end{document}